# Operational Experience with Synchrophasor-Based Oscillation Monitoring at RTE France

| Saugat Ghimire | Vaithianathan “Mani” Venkatasubramanian* | Gilles Torresan | Stephane Hivart |
|---|---|---|---|
| **Washington State University** | **Washington State University** | **RTE** | **RTE** |
| **USA** | **USA** | **France** | **France** |
| **saugat.ghimire@wsu.edu** | **mani@wsu.edu** | **gilles.torresan@rte-france.com** | **stephane.hivart@rte-france.com** |

## SUMMARY

Oscillations in electrical quantities are inherent to power systems and arise from interactions among system components, and are defined by the system’s electromechanical modes. Poorly damped oscillations can adversely affect power quality, equipment health, and the protection system. Since modal damping varies with operating conditions, continuous monitoring of system modes is essential for maintaining stability. Motivated by this, RTE, the French transmission system operator, has implemented an online Oscillation Monitoring System (OMS) based on synchrophasor measurements. The OMS detects and tracks low-damped modes in real time and issues alarms to operators, enabling timely corrective actions. In particular, RTE adjusts the tie-line power flow between France and Spain to enhance damping of the problematic east–central–west mode. This paper presents RTE’s operational experience with the OMS, detailing its overall framework and the modal estimation algorithms it employs. Three representative cases of low-damped modes, including the 2025 pre-Iberian blackout oscillations, are analyzed to illustrate the system’s performance. The paper also discusses practical challenges encountered in the online implementation of the OMS and outlines strategies adopted to overcome them.

# 1 Introduction

The dynamic interactions among various components of a power system can manifest as oscillations in voltage, frequency, or power flows in different sections of the power system. The system's modes characterize the natural oscillations resulting from such interactions. Sustained (or growing) oscillations, associated with the small-positive (or negative) damping ratios of the modes, can cause poor power quality, equipment damage, unwanted operation of circuit breakers, and even blackouts. Accordingly, continuous monitoring of power system modes is necessary to enable timely, appropriate measures to prevent or mitigate such issues.

The widespread implementation of synchrophasors has enabled online estimation of power system modes. Multiple algorithms in the literature use synchrophasor measurements for online modal estimation [1]-[5]. The approaches used by these algorithms span a wide range, from frequency-domain analysis [2] to image-based machine learning [5], each offering distinct advantages. Modal estimation algorithms can be broadly categorized into ringdown and ambient analysis. The ringdown analysis algorithms estimate the system modes from post-disturbance oscillation measurements. In contrast, ambient analysis algorithms continuously estimate the system's modes using normal operation measurements. Thus, ringdown analysis assists post-disturbance corrective actions, whereas ambient analysis supports continuous system monitoring and preventive measures.

RTE, the transmission system operator (TSO) of the French power network, has implemented, since June 2023, a synchrophasor-based online OMS assembling software components, the principal one being the “Modal Analysis and oscillation TRAcking (MANTRA)”, developed by Washington State University and Phasor Informatics LLC [6]. The OMS provides a unified framework that leverages multiple ringdown and ambient algorithms to deliver high-confidence estimates, a low-damping alarming system, and an operator-friendly interface. This paper discusses RTE's operational experience with the OMS and its use to take remedial actions for poorly damped modes. The paper presents an analysis of multiple oscillation events, including the 2025 Iberian blackout. The paper also discusses the challenges in the online implementation of the oscillation monitoring system and the strategies to address them.

The rest of the paper is organized as follows. Section 2 outlines the RTE network and its dominant modes. Section 3 describes the online oscillation monitoring system implemented at the RTE control center. Section 4 discusses three low-damped oscillation events. Section 5 explores implementation challenges and mitigation strategies. Section 6 concludes the paper.

# 2 Background and System Description

Multiple national power grids across Europe combine to form one of the largest power systems in the world, the Continental Europe Synchronous Area (CESA). The French grid, operated by RTE, is part of CESA and has strong transmission ties with neighboring countries; thus, it experiences oscillations driven by modes that are dominant in CESA. Three inter-area modes, viz., the east-west mode, the east-central-west mode, and the north-south mode, are dominant in the system. The east-west mode is generally well damped, whereas the east-central-west and north-south modes can become poorly damped depending on operating conditions. The participation of the east-central-west mode is significant in the French grid.

The event that triggered the need to monitor oscillations in real time occurred on December 1, 2016 [7]. Without providing details, Figure 1 shows the PMU-measured frequency in several regions of Continental Europe during the event. At the time indicated by the red line, the exchange from Spain to France was reduced by 1250 MW to restore N-1 security, and the mode damping increases simultaneously. This strong oscillation event, completely unforeseen at the time, has prompted intensive efforts to implement an OMS in the RTE control room. This event also emphasizes the role of the exchange between Spain and France to dampen this mode. In fact, after various common stability studies between Red Electrica (Spanish TSO) and RTE, a comprehensive operational procedure has been designed to address the East-Center-West mode [8], in conjunction with the use of OMS in Spain and France. This procedure mainly involves: 1) changing the control of the HVDC link between the two countries from an AC emulation mode to the DC power control mode, and 2) reducing the AC power export from Spain to France in coordination between RTE and Red Electrica, the Spanish TSO.

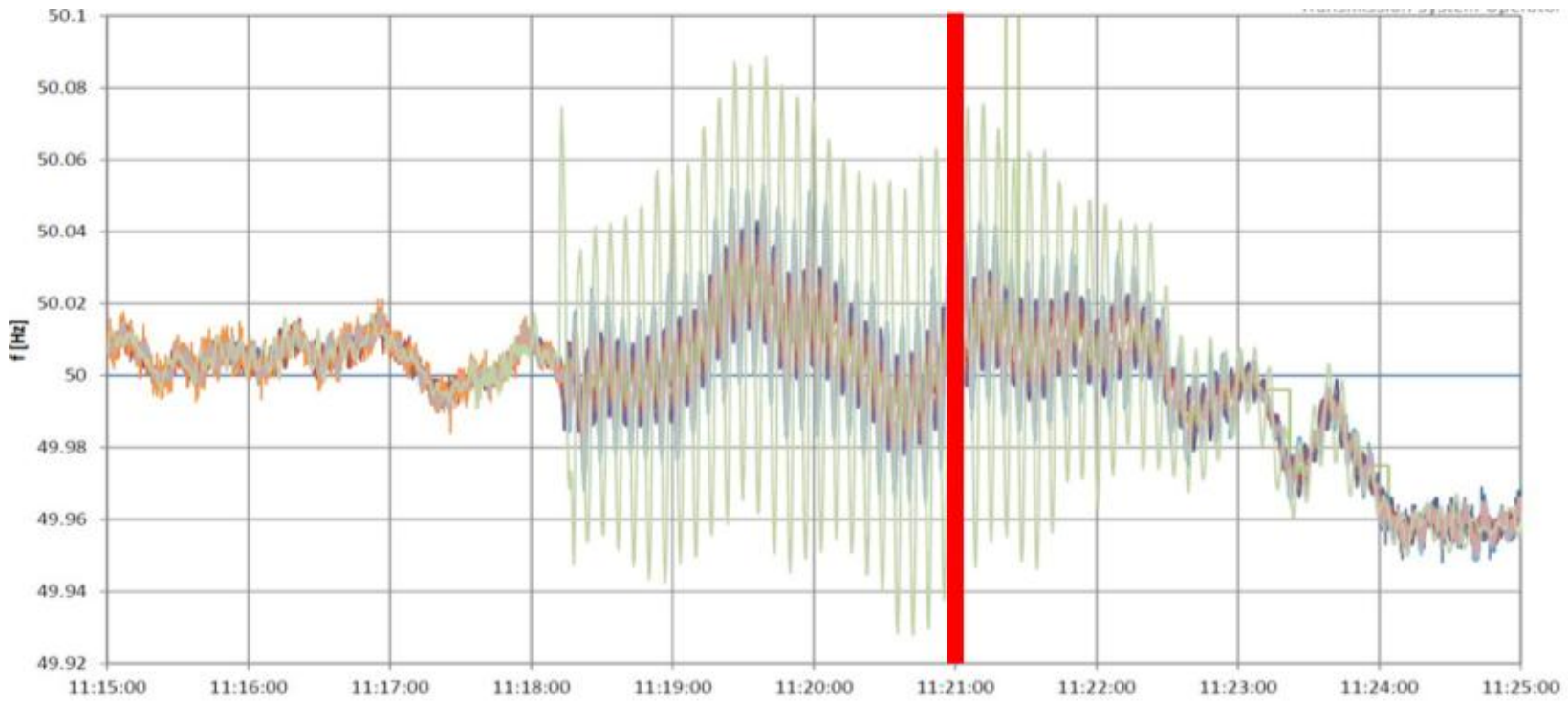

***Figure 1 - Frequency oscillations due to poorly damped east-central-west mode [7]***

This operational procedure has been implemented for the past few years and has been successfully applied several times to mitigate problematic oscillations. Issuing an alarm signal that entails such control actions requires high confidence in mode estimation and accurate mode tracking, since the control actions can be mode-specific. Online monitoring of modes can be challenging when multiple modes are close in frequency, or when a forced oscillation from periodic disturbances has a frequency near a natural mode. A robust OMS is therefore valuable to a system operator, as it provides insight into the system’s small-signal stability and supports stability enhancement through appropriate control actions.

# 3 Oscillation Monitoring System

The architecture of the implemented OMS is presented in Figure 2. Different components of architecture are discussed as follows.

## 3.1 PMU collection

RTE is collecting around 50 PMUs in France and across Europe, as shown in Figure 3. The good spatial distribution of PMUs helps discriminate among European modes using their mode shapes. The online streams of time-synchronized measurements from phasor measurement units (PMUs) in the power system are sent to openPDC [9], an open-source phasor data concentrator that provides a platform for applications to access these data streams. The modal estimation algorithms are packaged into MANTRA and are implemented as action adapters in openPDC.

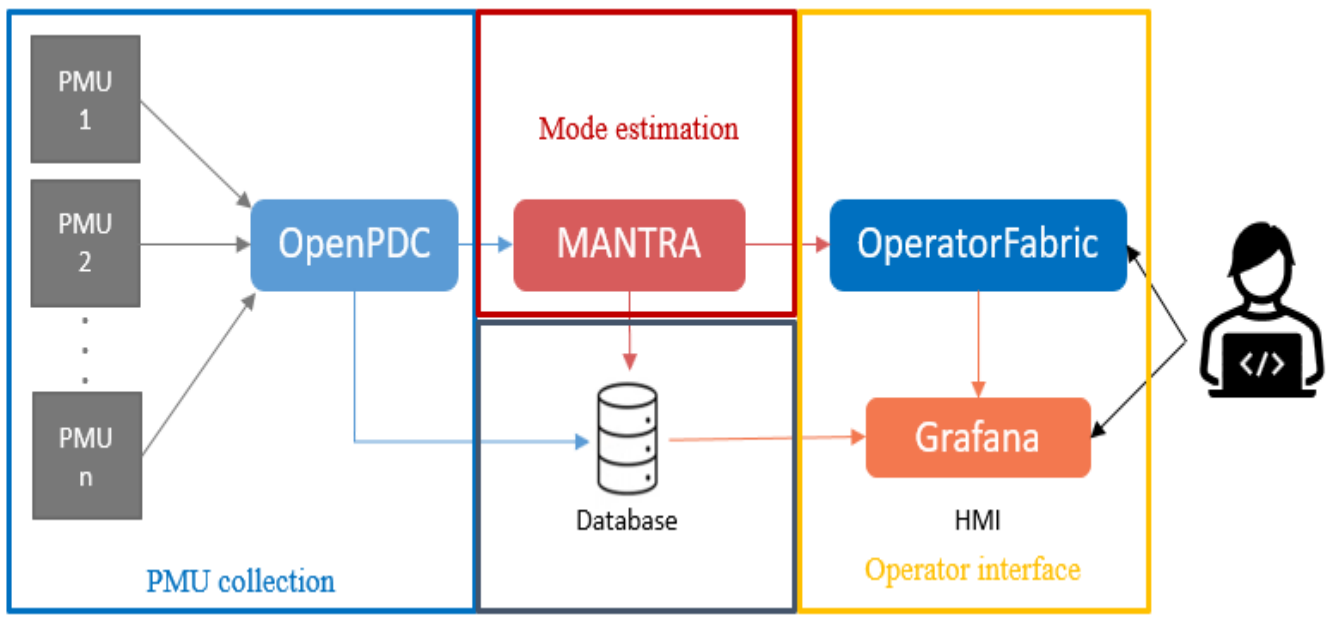

***Figure 2 - OMS Architecture***

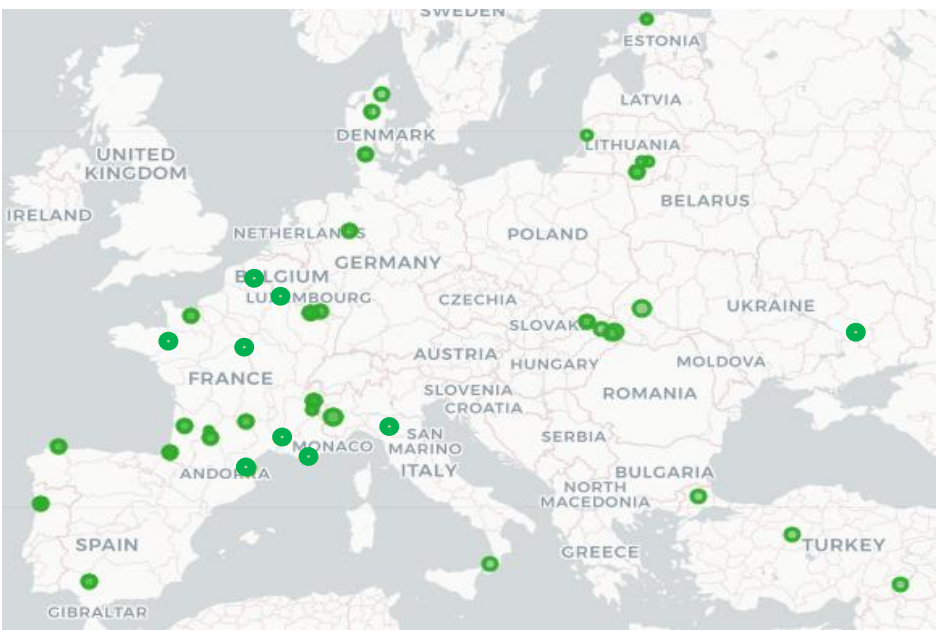

***Figure 3 - PMUs collected by RTE***

## 3.2 Mode estimation

The OMS implements multiple algorithms to provide high-confidence results. Two ambient analysis algorithms, Fast Frequency Domain Decomposition (FFDD) and Fast Stochastic Subspace Identification (FSSI), have been integrated into the framework to enable continuous estimation of power system oscillatory modes. Identifying poorly damped modes under ambient operating conditions enables early warning for system operators. FFDD is a frequency-domain technique that avoids computationally intensive procedures, such as singular value decomposition and cross-spectrum estimation, that are required by conventional frequency-domain decomposition methods [2]. As a result, it is computationally efficient and well-suited for online monitoring of ambient modes. However, its estimation accuracy deteriorates when multiple modes are closely spaced in frequency. In contrast, FSSI is a time-domain algorithm that exploits the block structure of system matrices to enable parallelized singular value decomposition, leading to faster computation than other SSI-based approaches [3]. FSSI can accurately estimate modal frequencies, damping, and mode shapes from ambient data, effectively distinguishing modes with nearly identical frequencies. It is also capable of differentiating forced oscillations from natural oscillations. FSSI requires a longer data window than FFDD for reliable estimation. RTE uses FFDD for real-time operator alarms but uses both FFDD and FSSI for an expert profile.

The measurements obtained during ring-down events, such as transmission line faults, generator outages, or sudden loss of large loads, are used to estimate the system’s oscillatory modes. Within the OMS framework, four ring-down analysis algorithms: Prony, Matrix Pencil (MP), Eigensystem Realization Algorithm (ERA), and Hankel Total Least Squares (HTLS), are implemented as the Event engine, for this purpose [1]. They estimate modes only after an oscillation event. Compared to ambient analysis methods, ring-down algorithms require shorter data windows and offer faster computation [10]. Consistently employing multiple ring-down techniques with cross-validation across their estimates enhances reliability and helps mitigate the limitations of individual methods, particularly those caused by measurement noise or system nonlinearities.

The modal estimates are used by the alarming system, which generates alarm signals when the east-central-west mode is poorly damped and alert signals when other modes are poorly damped. The distinction between the east-central-west mode and other modes in the system is important, as this mode has historically been problematic, and the remedial action of changing the tie-line flow between France and Spain is specific to this mode. Such a distinction is achieved by clustering low-damped mode estimates using mode-shape information, as discussed in [11]. MANTRA creates CSV files detailing modal information for consistent low-damped modes, which are then processed by other modules in the OMS.

## 3.3 Operator interface

In the event of an alarm, operators are notified via OperatorFabric. This is an open-source platform that enables interactive, comprehensive visualization for power system operators [12]. The aim of this tool is to provide operators with a single platform that aggregates critical information from multiple processes, enabling efficient event management. First, the alarm CSV files from MANTRA are pre-processed by a Python script. This step is crucial, as it determines which information will be provided to operators or R&D, at what severity level, and at what frequency. The outputs of this step are JSON files containing the necessary information coming from MANTRA. Then, OperatorFabric receives the JSON files. A screenshot of the OperatorFabric interface is shown in Figure 4. The alarms in OperatorFabric are linked to a Grafana-based [13] Human Machine Interface (HMI), which displays PMU curves and detailed MANTRA results. Figure 5 shows a screenshot of an HMI screen.

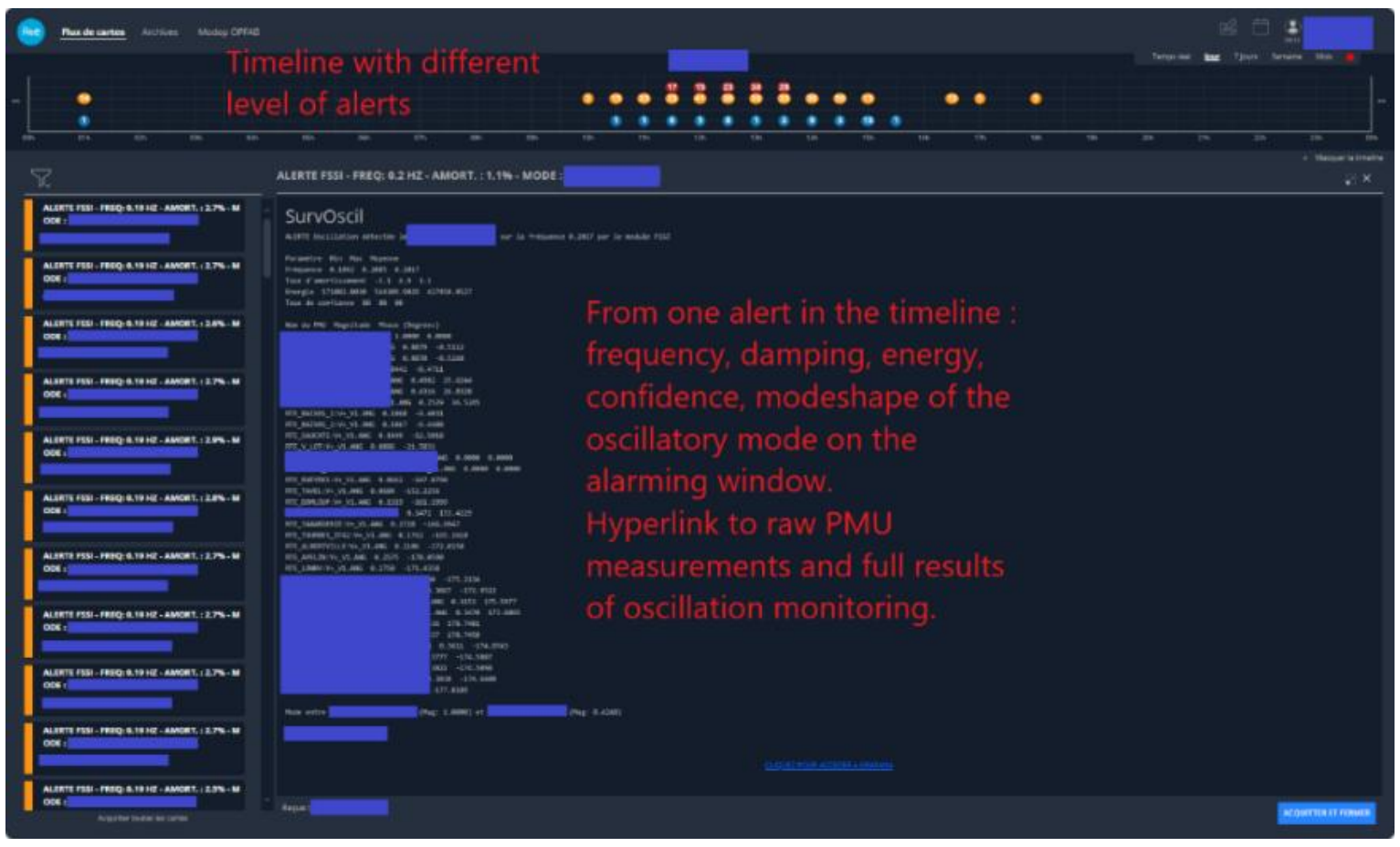

***Figure 4 - OperatorFabric screenshot (The text in red are annotations)***

## 3.4 Database and Offline Analysis

The results from the OMS are also stored in a database that can be used for post-contingency offline analysis to gain deeper insights into oscillation events and the system modes.

## 3.5 RTE hardware implementation

To run all the algorithms (FFDD, FSSI and EVENT), RTE is using a Windows server equipped with Intel Xeon Gold 6226 @2.9 GHz and 128 Go de RAM. To avoid any collapse of the server, the algorithms are parametrized depending on their computational burden, as given in Table 1.

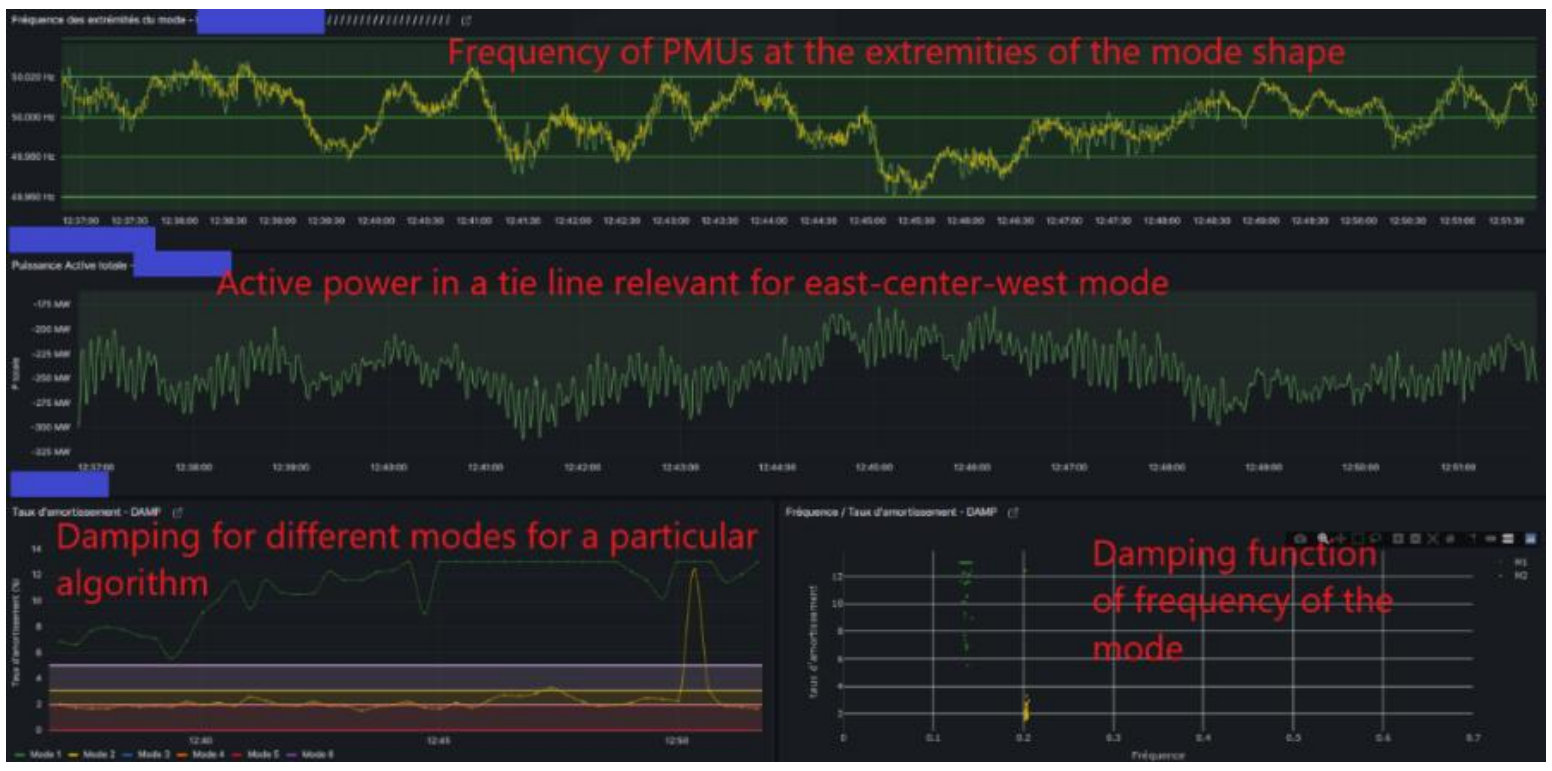

***Figure 5 - HMI screenshot (The text in red are annotations)***

***Table 1 - Parameters of modal estimation algorithms***

| Algorithm | Number of PMUs | PMU reporting rate (frames per second) | Refresh rate (s) |
| --- | --- | --- | --- |
| FFDD | 50 | 50 | 20 |
| FSSI | 50 | 25 | 20 |
| EVENT (ERA, MP, HTLS) | 30 | 10 | 1 |

## 3.6 Conclusion on the OMS

The implementation presented here has the advantage of versatility as it is “easy” to add more PMUs (if the computational burden allows it), modify the alarm criteria, what information is brought to the attention of the operator/back office, and how it is presented. The same bricks could be used to create a completely different TSO implementation.

# 4 Case Studies

This section presents three poorly damped oscillation events observed in the RTE network, which were detected by the OMS, prompting the operators to take necessary actions when needed.

## 4.1 East-central-west mode oscillations

Figure 6 shows the flow of active power from Spain to France May $21^{st}$ 2025 during an operating condition that resulted in poor damping of the east-central-west mode. It can be observed that the power import to France is high initially.

Figure 7 shows the timeline of the operator interface. The first red bullet indicates the beginning of an oscillation event that needs action to improve the damping, the blue bullet one hour later indicates that the oscillation event is still ongoing, and the last red bullet indicates the end of the event. Figures 8 and 9 show the frequency, damping ratio, and energy of a 0.2 Hz mode estimated by FFDD and FSSI algorithms, respectively. The damping ratio of the mode is initially low, and its mode shape estimates, shown in Figures 10 and 11, indicate the low-damped mode to be the east-central-west mode. Since it is the east-central-west mode and the other conditions, as discussed in Section 2, were satisfied, alarm signals were generated by the OMS. Following this, the power exchange between France and Spain was reduced, as seen in

Figure 6. After the reduction, the mode's damping ratio improved, indicating a transition toward a more stable system. Since the oscillations were not of large amplitude, the ringdown algorithms did not produce any estimate.

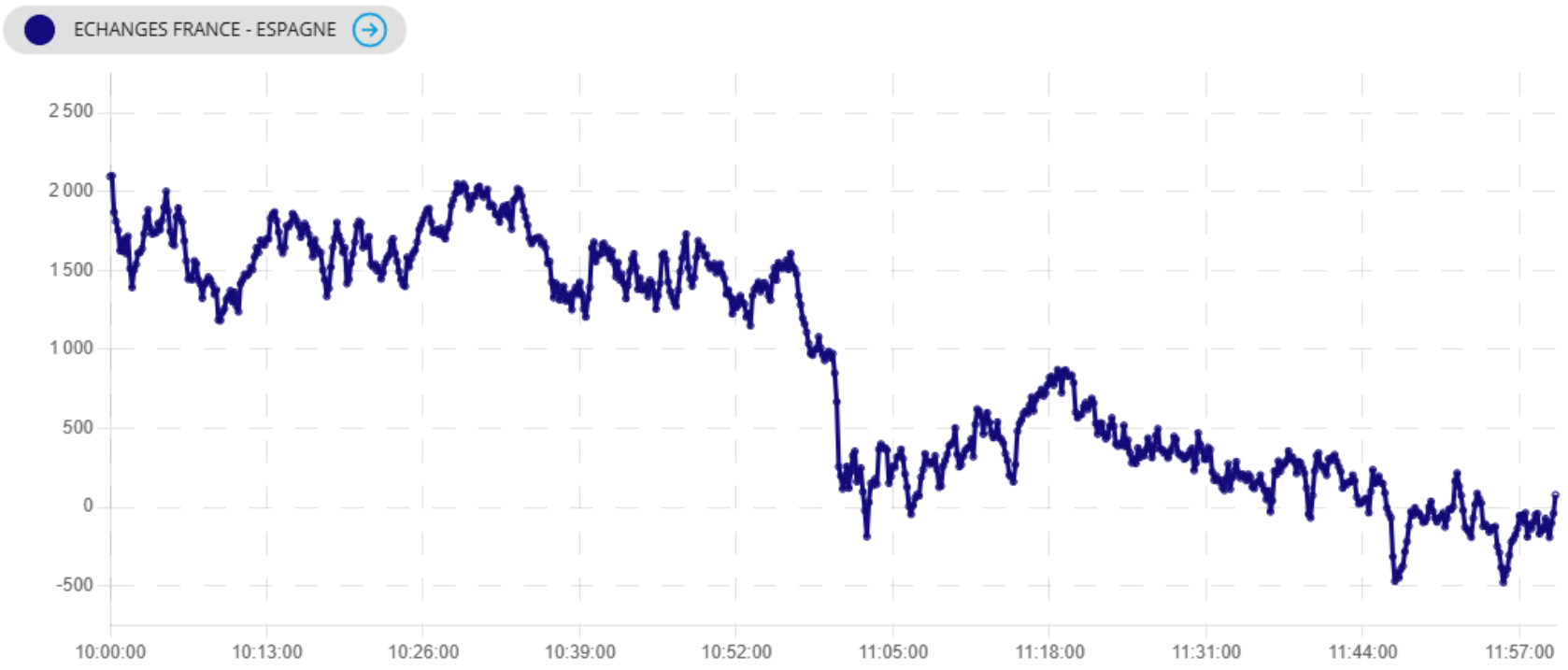

***Figure 6 - Power import from Spain to France during the poorly damped east-central-west mode***

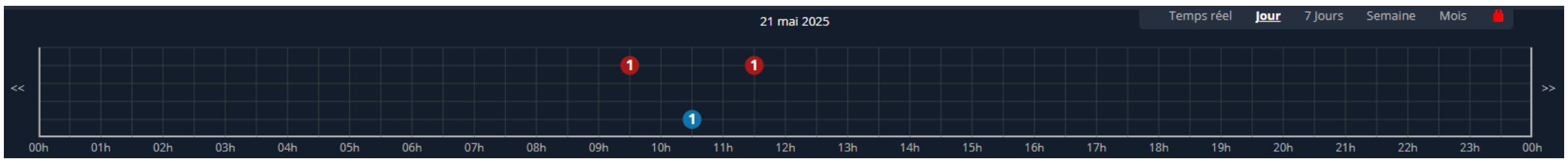

***Figure 7 - Operator Fabric timeline on the day of the event (Operator profile)***

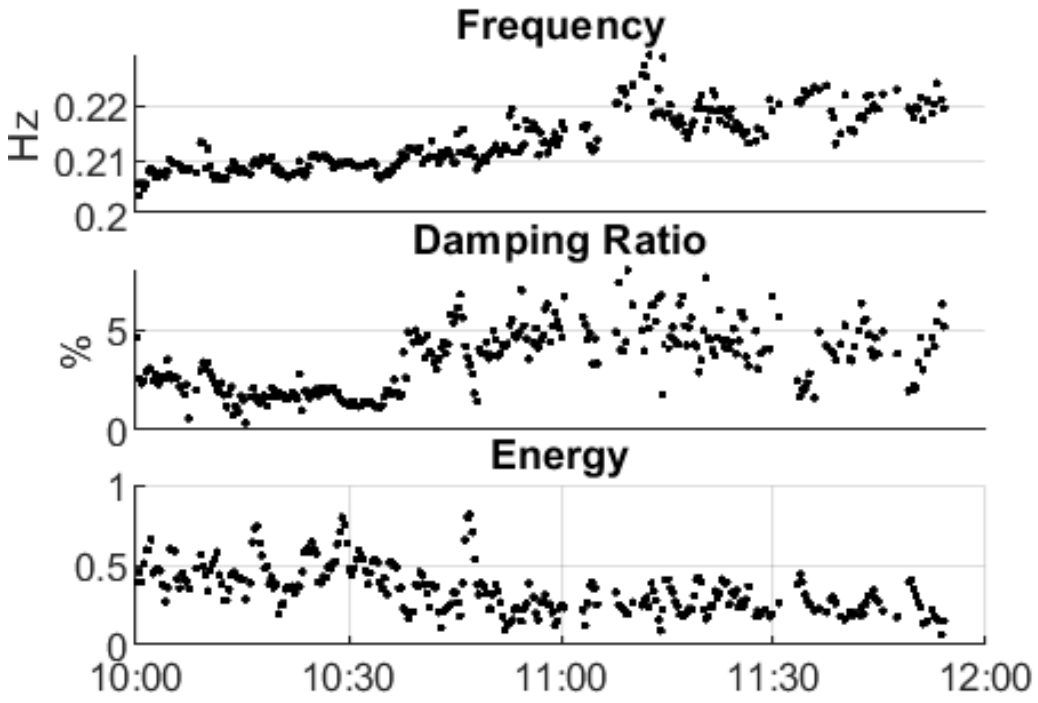

***Figure 8 - East-central-west mode (FFDD)***

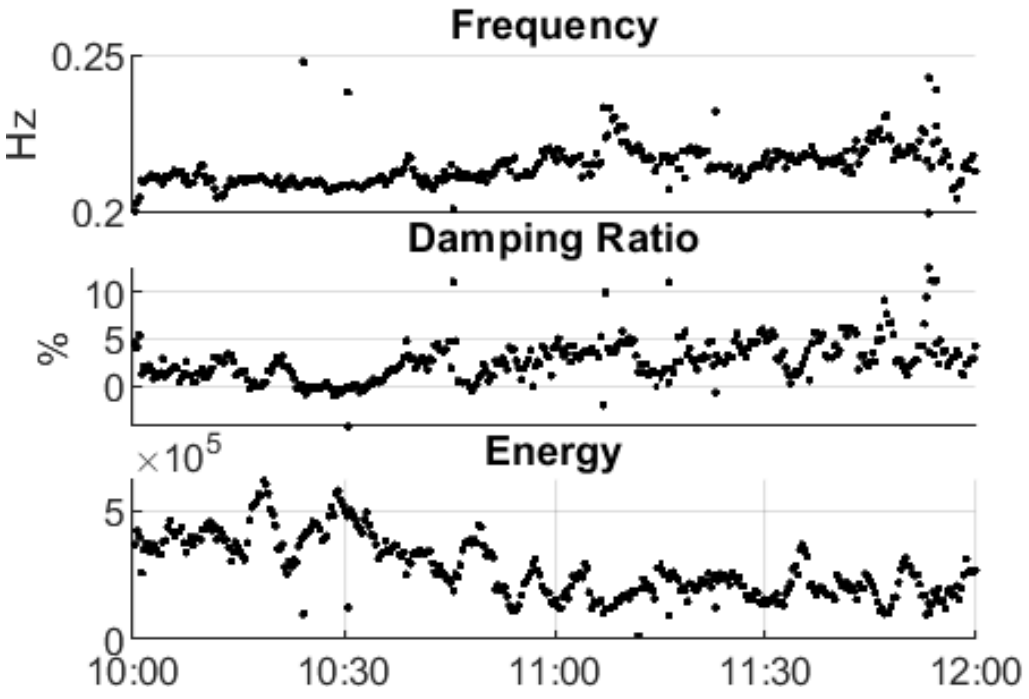

***Figure 9 - East-central-west mode (FSSI)***

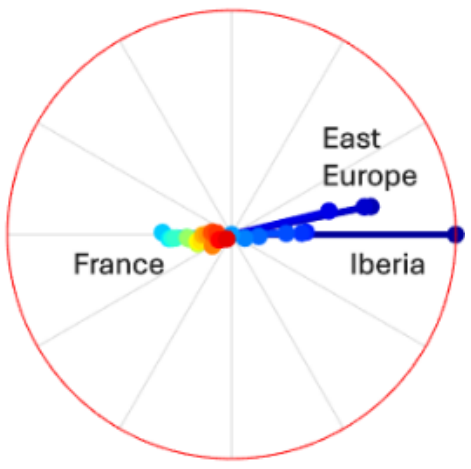

***Figure 10 - MS of 0.2 Hz mode (FFDD)***

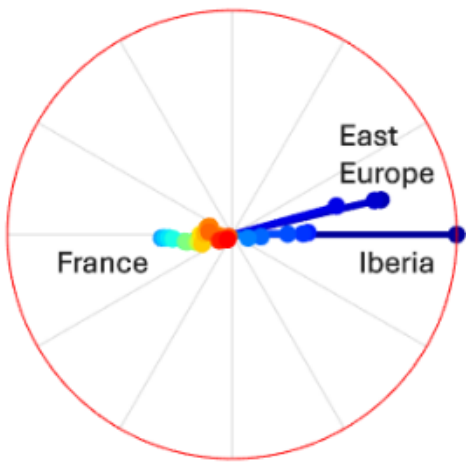

***Figure 11 - MS of 0.2 Hz mode (FSSI)***

## 4.2 High frequency oscillations

Since electromechanical oscillations in traditional power systems are generally low-frequency, the OMS used in the RTE control center is configured to estimate modes up to 2 Hz. As newer, higher-frequency oscillations are observed in the system with increased penetration of inverter-based resources, RTE has deployed a second OMS server dedicated to scanning high-frequency modes, which is not currently used by operators. Figure 12 shows measurements of 3.4 Hz oscillations in the RTE system, detected by the OMS on the R&D server. Figure 13 presents the timeline of the R&D server interface.

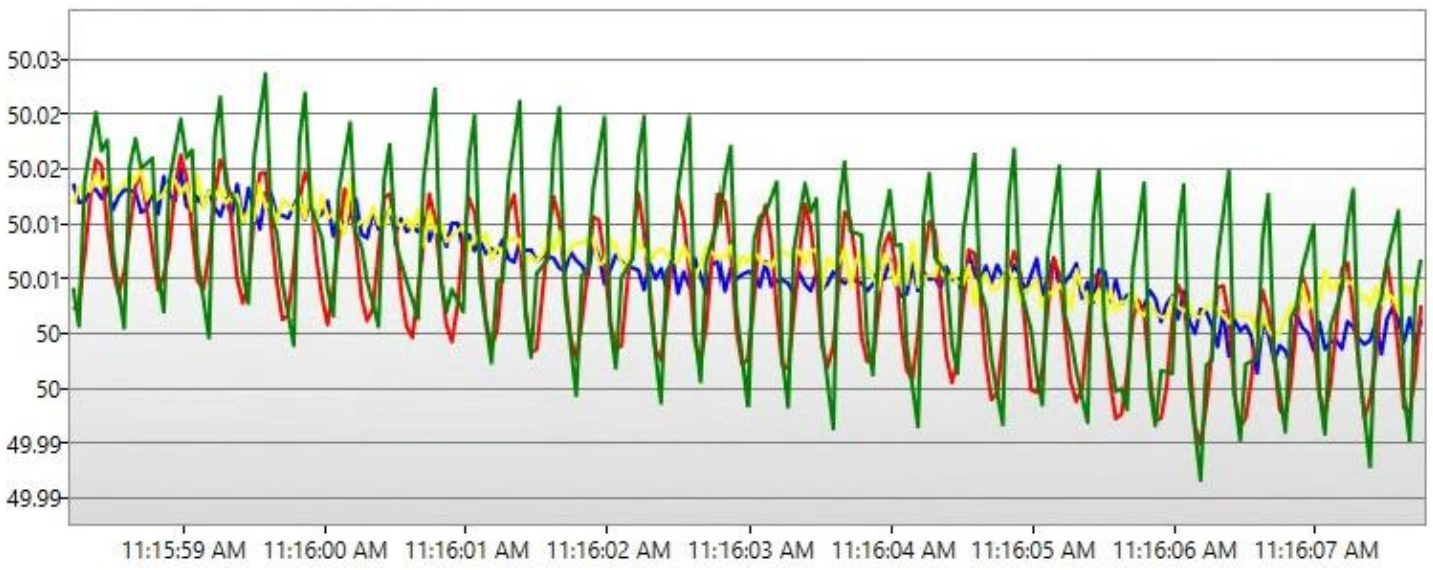

***Figure 12 – Frequency measurements during poorly damped 3.4 Hz oscillations***

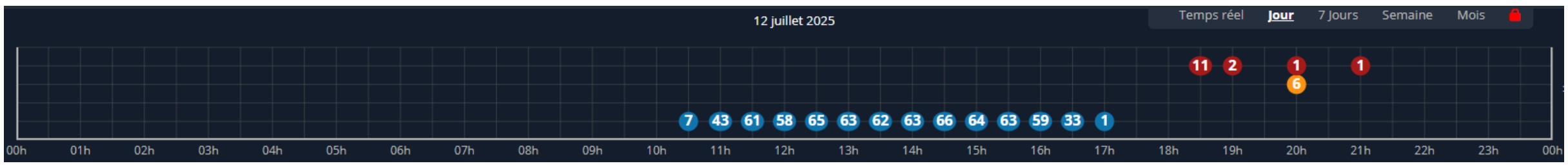

***Figure 13 - Operator Fabric timeline the day of the event (Expert profile)***

The blue bullets indicate alarms for modes for which no action is expected from RTE. For that particular case, all these bullets correspond to the 3.4 Hz mode. The modal estimation results for FFDD and FSSI are shown in Figures 14 and 15. The mode is detected for about 5.5 hours and is poorly damped throughout. The mode shapes shown in Figures 16 and 17 indicate that the mode is dominant in Northern Europe, which is swinging together against France. However, since this was not the east-central-west mode, no alarm was triggered to require operator action.

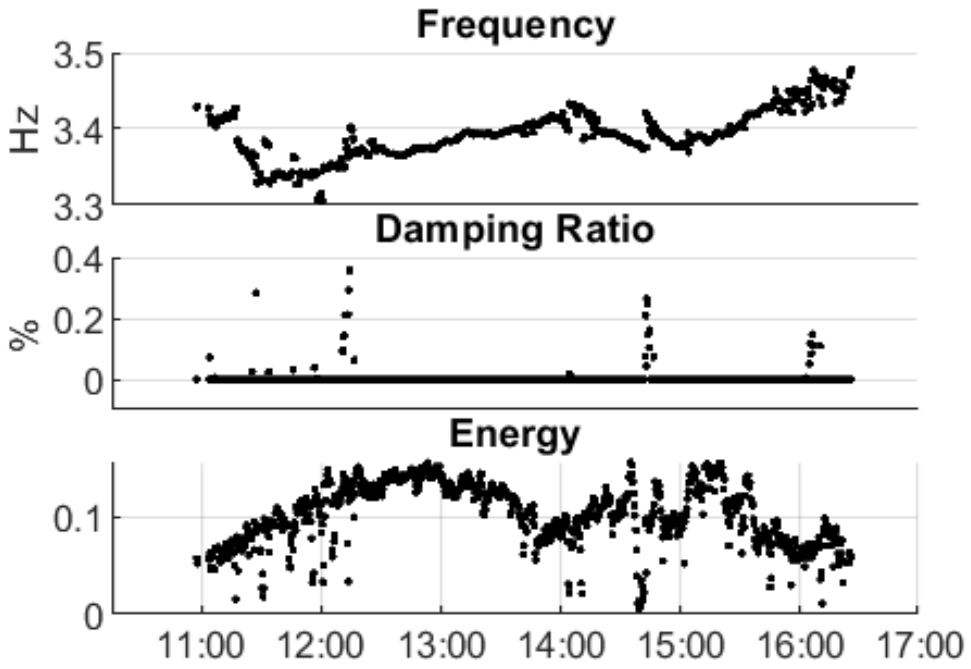

***Figure 14 – 3.4 Hz FFDD***

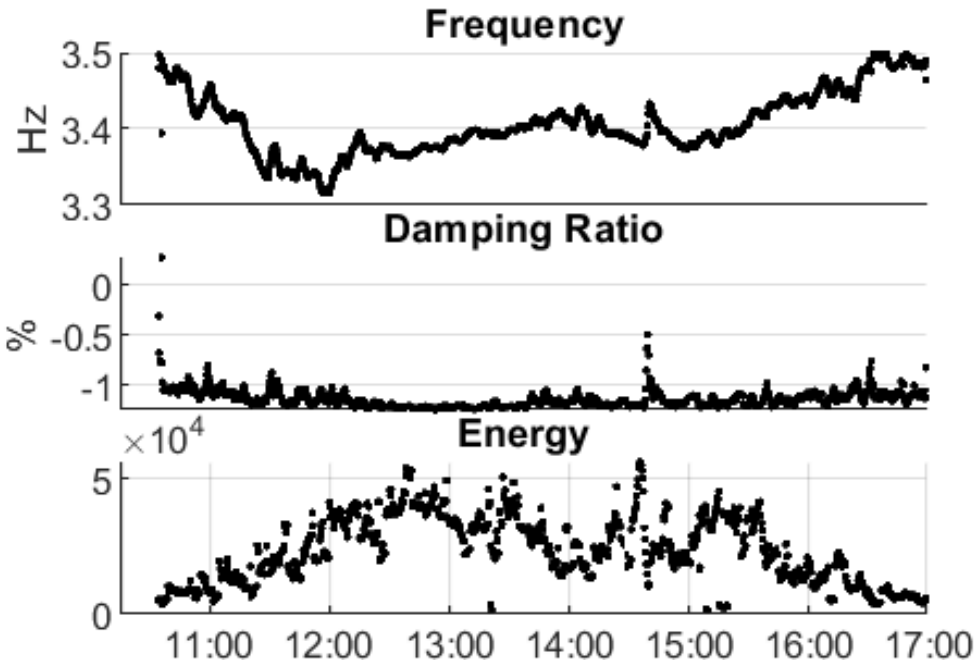

***Figure 15 – 3.4 Hz FSSI***

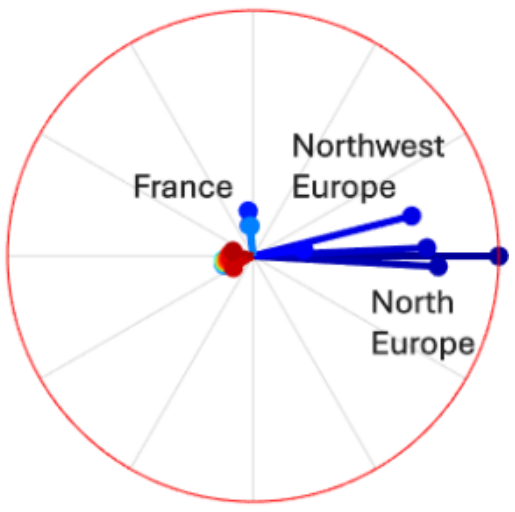

***Figure 16 - MS of 3.4 Hz mode by FFDD***

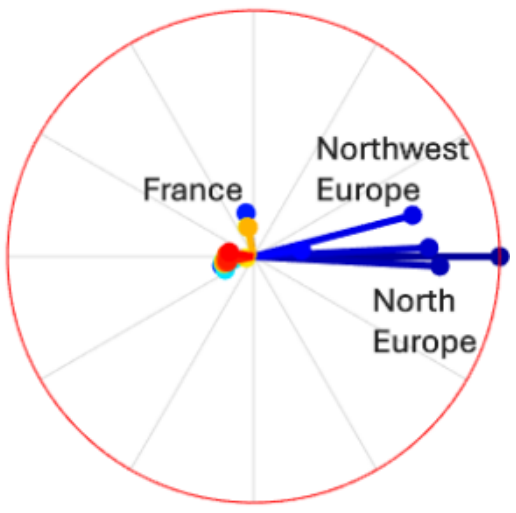

***Figure 17 - MS of 3.4 Hz mode by FSSI***

## 4.3 Pre-Iberian blackout oscillations from April 2025

Figure 18 shows the oscillations that were observed before the Iberian blackout in April 2025. Two episodes of significant oscillations can be observed: one starting at about 12:04 and the other at about 12:19. The poorly damped oscillation at 12:04 is at 0.6 Hz as seen in Figures 19 and 20. The mode shapes in Figures 21 and 22 indicate that these oscillations are severe in northern and southern Iberia and are out of phase by 90 degrees. Since this is not the east-central-west mode, no alarms were raised for the operators. However, there was a change of tie-line flow after these oscillations due to REE’s request.

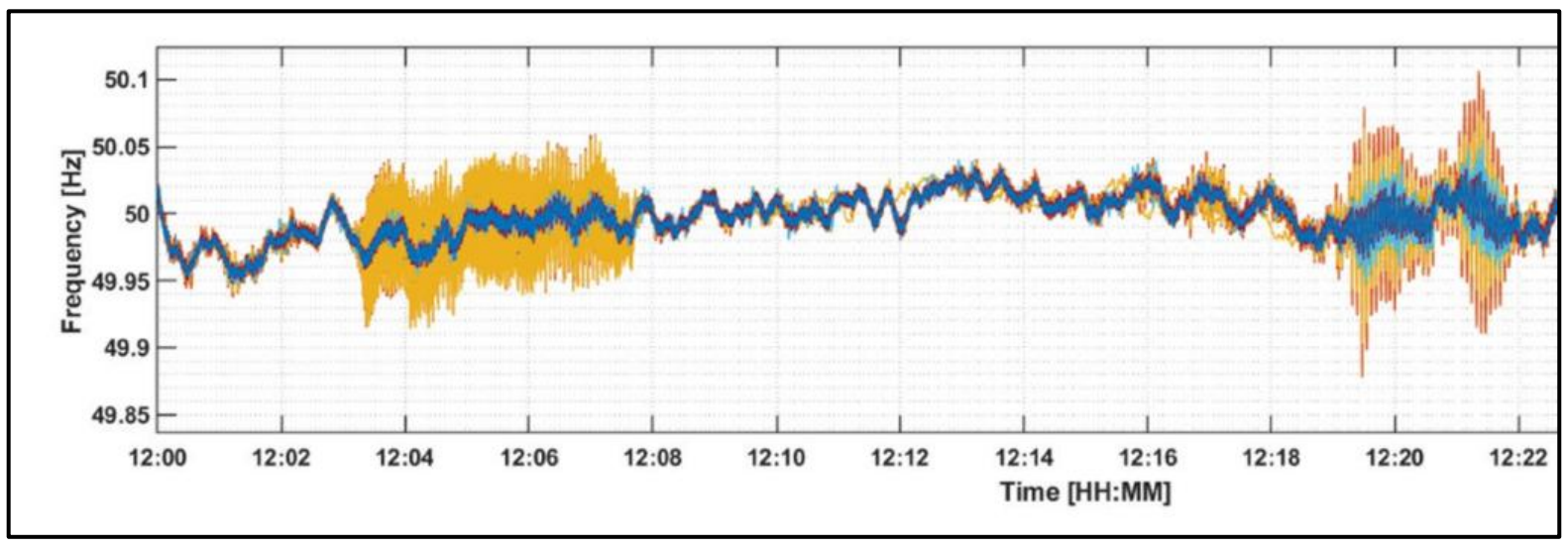

***Figure 18 - Oscillation observed before the Iberian Blackout [8]***

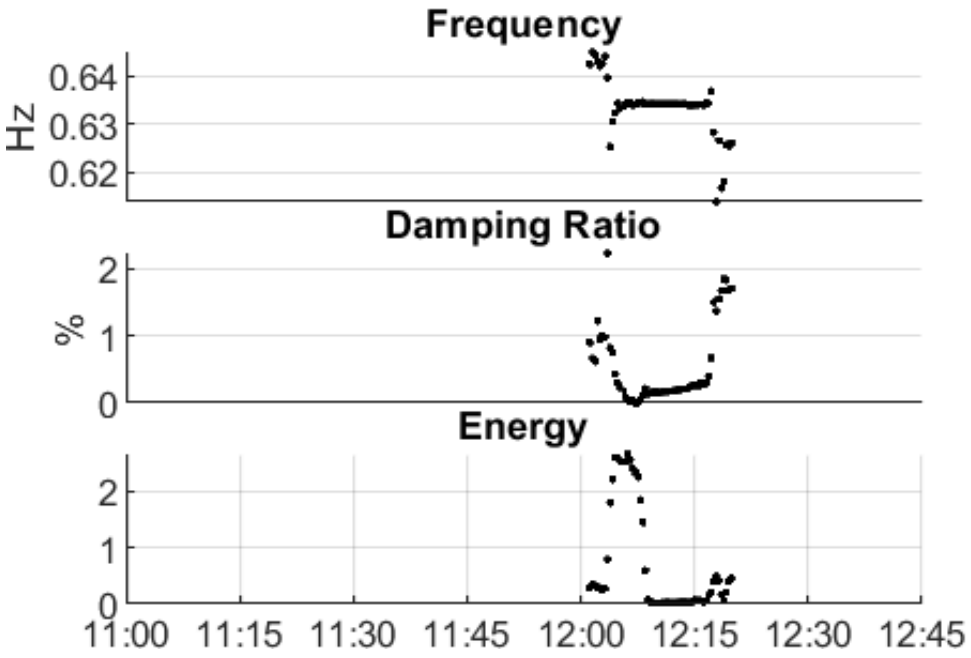

***Figure 19 - 0.6 Hz mode (FFDD)***

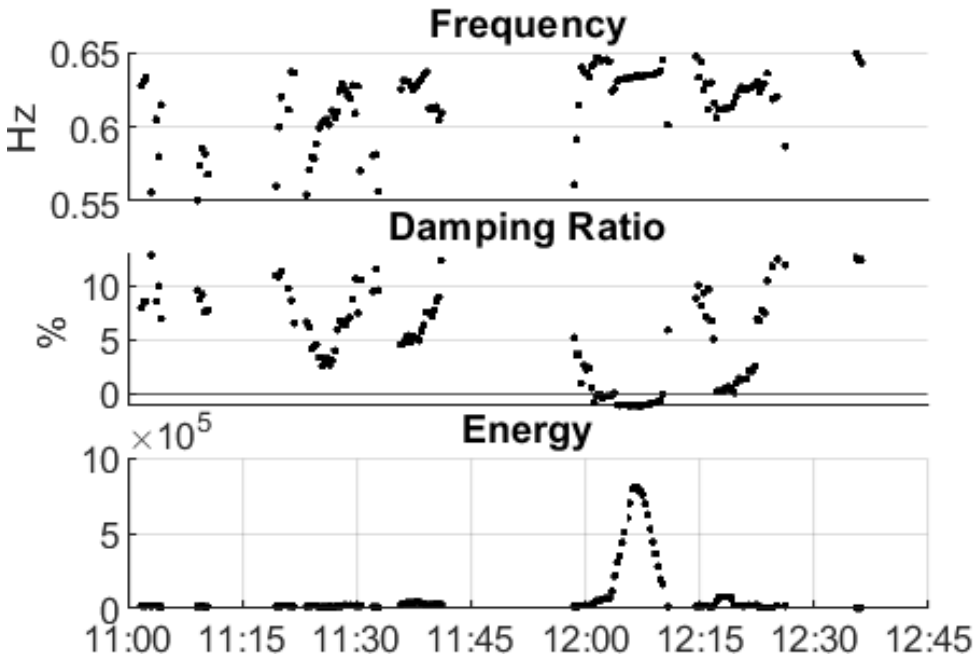

***Figure 20 - 0.6 Hz mode (FSSI)***

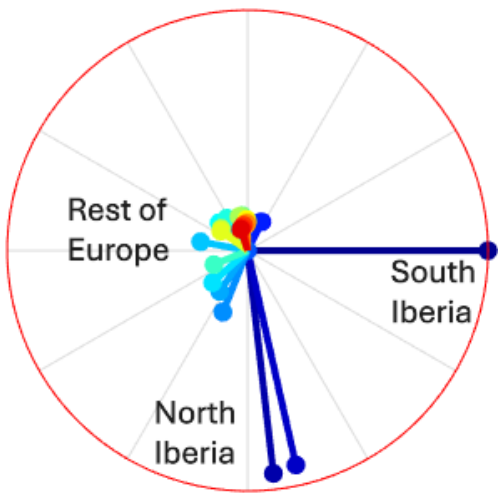

***Figure 21 - MS of 0.6 Hz mode (FFDD)***

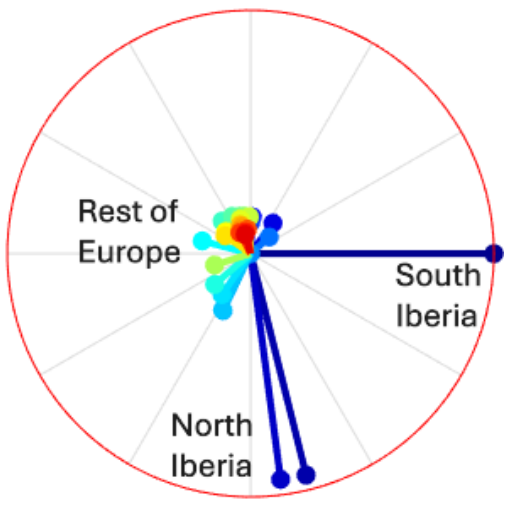

***Figure 22 - MS of 0.6 Hz mode (FSSI)***

Figures 23 and 24 show that the low-damped oscillations at 12:19 have a frequency of 0.2 Hz, and the mode shapes in Figures 25 and 26 reveal that this is the east-central-west mode. Also, because the oscillations were high-amplitude, as indicated by high energy around 12:19, the ringdown algorithms triggered and issued low-damping alarms to the operators. This is indicated by 3 red bullets in Figure 27: two correspond to the start and end of low-damped oscillations identified by ambient analysis, and one corresponds to the ringdown analysis.

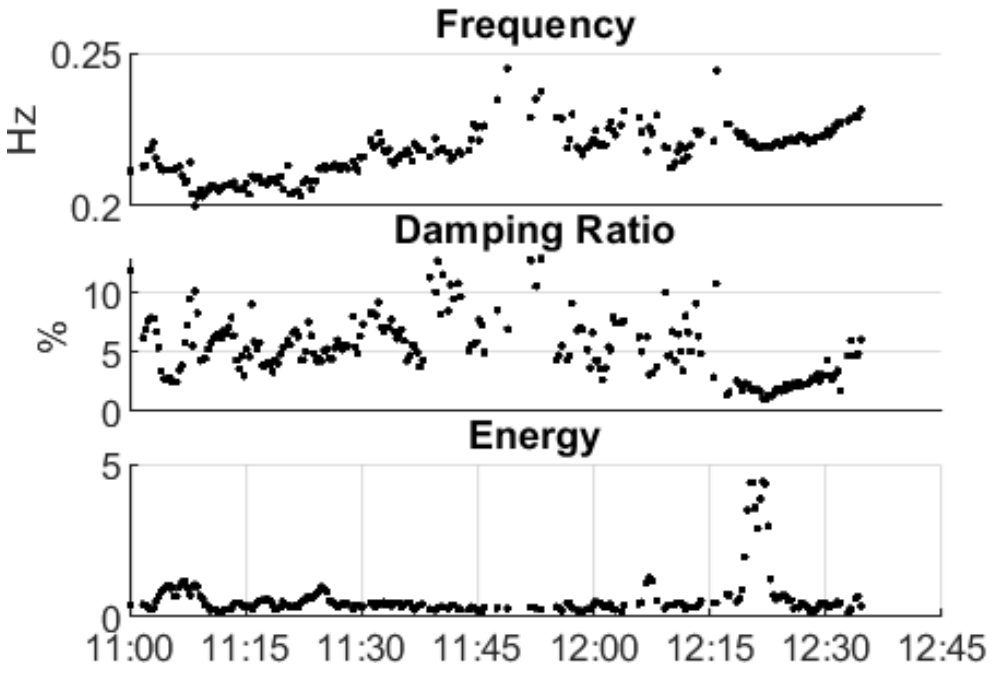

***Figure 23 - 0.2 Hz mode (FFDD)***

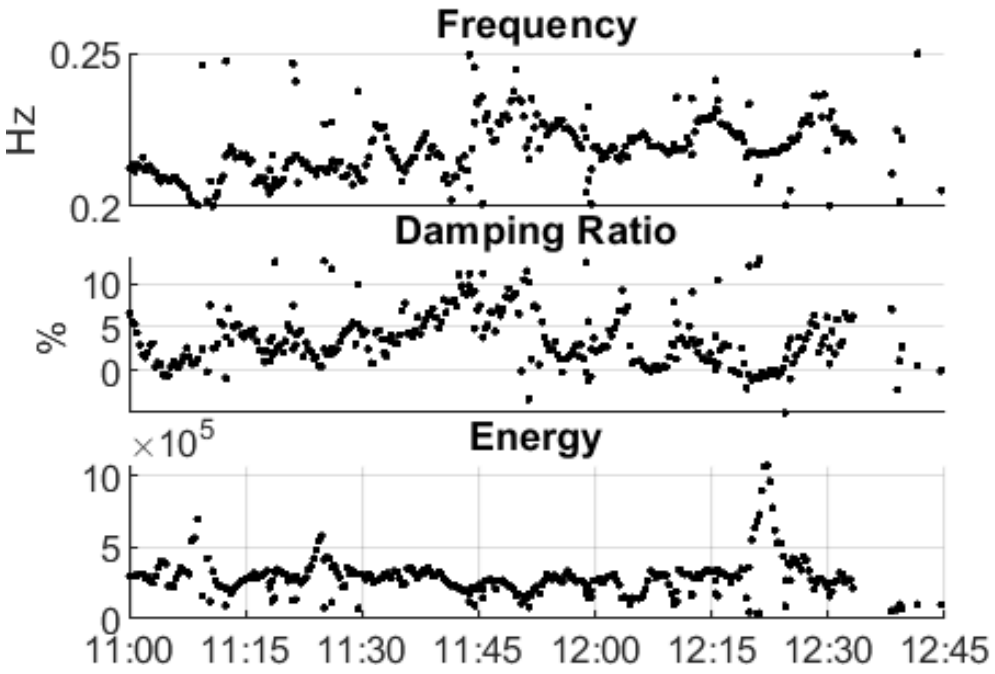

***Figure 24 - 0.2 Hz mode (FSSI)***

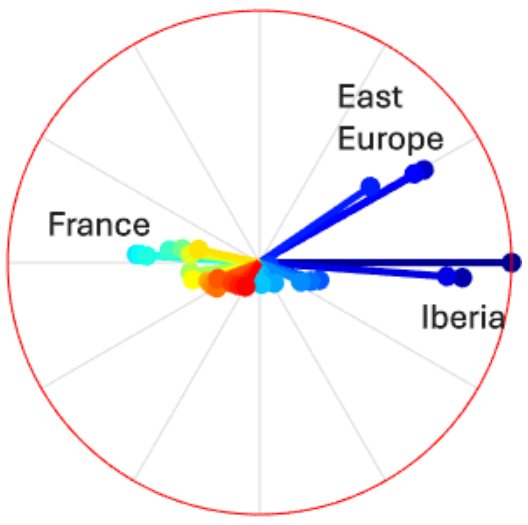

***Figure 25 - MS of 0.2 Hz mode (FFDD)***

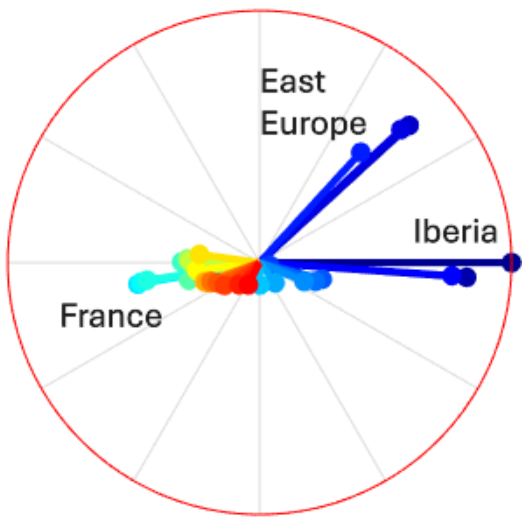

***Figure 26 - MS of 0.2 Hz mode (FSSI)***

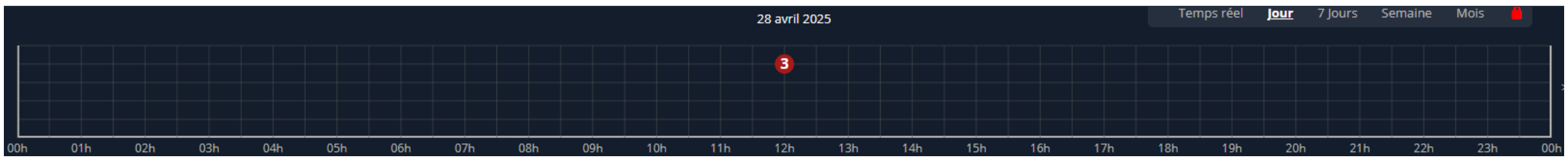

***Figure 27 - User interface (Operator profile)***

Focusing on the morning period, in the expert profile in Figure 28, red bullets correspond to ambient (mostly FSSI alerts that are not used at the moment in operation) and event alerts on East-Center-West mode. Blue bullets correspond to spurious modes of FSSI and also high amplitude alerts on the 0.6 Hz mode.

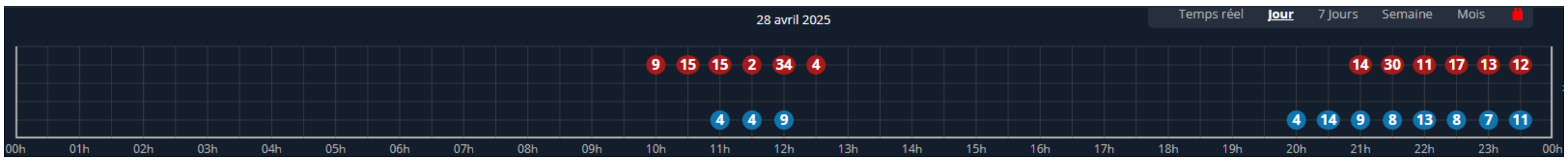

***Figure 28 - User interface (Expert profile)***

# 5 Challenges and Strategies

An online OMS should be accurate and robust, as its results can lead operators to take actions that significantly change a system's operating condition. There are multiple challenges in implementing such an OMS; some of them and their mitigation strategies are discussed below.

## 5.1 Data quality issues

The accuracy of estimation algorithms depends on the quality of the input data. PMU measurements typically undergo long communication paths, making them prone to data quality issues. Severe problems, such as missing channels or time synchronization errors, are often flagged by the PDC and can be excluded from estimation. Measurement noise and sporadically missing data points can be mitigated using low-pass filtering and interpolation. Most importantly, estimation algorithms should be designed to be as robust as possible to minimize the impact of residual data quality issues.

## 5.2 Computational Burden

The online estimation of power system modes should be accurate and fast, as timely operator action can sometimes be crucial for system stability. To ensure high confidence in estimation accuracy, multiple algorithms are used, and the consistency of their results is verified. Parallelizing these algorithms yields faster results, but it significantly increases the computational burden. It has been found that techniques such as downsampling PMU measurements and judicious selection of model order can significantly reduce computational burden without compromising estimation quality [10].

## 5.3 Clustering and Identification of Modes

As discussed in Section 2, remedial actions to improve the damping ratio are often mode-specific, making accurate identification and tracking of system modes essential. However, both modal frequencies and damping ratios can vary with operating conditions, complicating mode identification. This challenge is further exacerbated by the intermittent observability of certain modes and the presence of multiple modes in close frequency proximity. To address these issues, a clustering algorithm [11] has been implemented that uses a moving data buffer to track low-damped mode estimates and leverages mode-shape information alongside frequency information to correctly identify and cluster modes across different time windows.

## 5.4 Rationalisation of the number of alarms for real-time operators

One important point raised by real-time operators during the operational implementation of the OMS was to limit the number of alarms and to send an alarm only when action is necessary. In fact, real-time operators are exposed to multiple alarms from different processes (flow management, voltage, cross-border exchanges, etc.), and the number of alarms per process needs to be rationalized. On the other hand, it is important to understand what happened to the system for people not subject to real-time constraints; in that case, the number of alarms is not a problem. In OperatorFabric, we have alarms that are specific to real-time operators and to experts. Figures 28 and 29 show a timeline of two OperatorFabric profiles for November 2025.

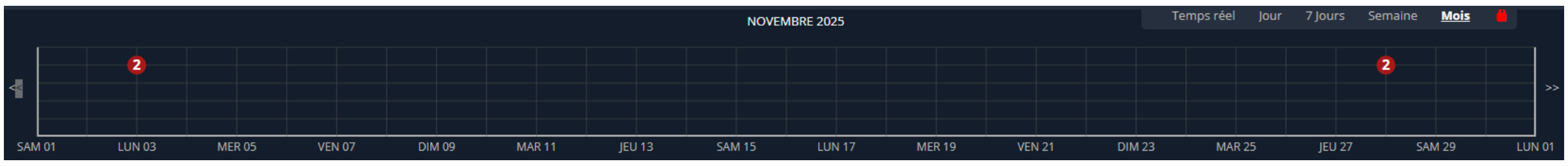

***Figure 29 - Real-time operator profile***

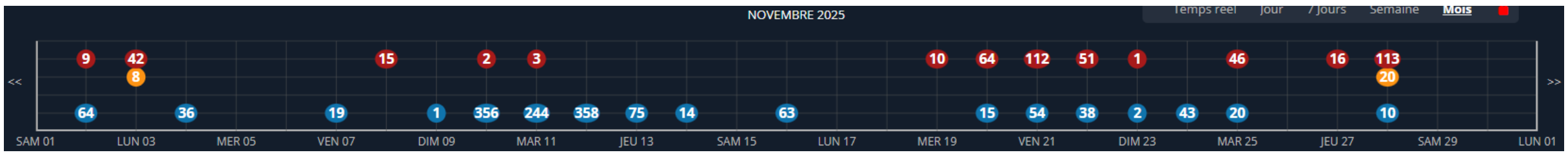

***Figure 30 - Expert profile***

## 5.5 Cybersecurity

Cybersecurity is a critical priority in the operation of essential infrastructures such as power systems. Its importance is further underscored by the fact that estimates derived from PMU measurements can prompt operator actions that significantly alter system operating conditions and, in extreme cases, compromise system stability. RTE implements multiple cybersecurity measures that cannot be disclosed here to preserve system security.

# 6 Conclusion

The paper presented operational experience with the synchrophasor-based online OMS at RTE’s control center. The system architecture was described, and real power oscillation events at RTE were analyzed. The results demonstrate that, on multiple occasions, OMS-generated alarm signals successfully alerted operators to poorly damped system modes and prompted timely control actions that improved modal damping. In addition, the paper discussed key challenges in implementing an online OMS and outlined strategies to address them.